\documentclass[graybox]{SNmult}

\usepackage{type1cm}
\usepackage{makeidx}
\usepackage{graphicx}
\usepackage{multicol}
\usepackage[bottom]{footmisc}
\usepackage{url}
\usepackage{newtxtext}
\usepackage[varvw]{newtxmath}

\makeindex

\begin{document}

\title*{Random-Subspace Ensembles for Hierarchical Archimedean Copulas}
\titlerunning{Random-Subspace HAC Ensembles}

\author{Ostap Okhrin\orcidID{0000-0002-8909-4861}}
\authorrunning{O. Okhrin}
\institute{Ostap Okhrin \at Chair of Applied Statistics, Technische Universit\"at Dresden, Dresden, Germany, \email{ostap.okhrin@tu-dresden.de}}

\maketitle

\abstract{Hierarchical Archimedean copulas (HACs) provide an interpretable representation of non-exchangeable multivariate dependence, but estimating a full hierarchy can become statistically unstable and computationally demanding in high dimensions. We propose a random-subspace ensemble of HACs fitted to subsets of variables and embedded into the full dimension by adding independent margins. The resulting copula mixture provides both a regularized dependence estimator and structural diagnostics based on co-clustering and subtree frequencies. We establish its validity and characterize the shrinkage induced by the independence embedding. Simulations demonstrate potential accuracy gains under sparse and weak dependence, while an empirical application to anthropometric data illustrates the additional structural information provided by the ensemble.
}

\section{Introduction}
\label{sec:introduction}

Copulas separate marginal behaviour from dependence \cite{Sklar1959,Nelsen2006}. For example, asset returns may exhibit stronger dependence within industrial sectors than across sectors. Modelling such groups becomes difficult as dimension increases.

Archimedean copulas are exchangeable. Hierarchical Archimedean copulas (HACs) relax this restriction through nested generators arranged in a tree \cite{McNeil2008,SavuTrede2010,OkhrinOkhrinSchmid2013a,OkhrinOkhrinSchmid2013b,GoreckiOkhrin2024}. Developments include software \cite{HofertMaechler2011,OkhrinRistig2014,GoreckiHofertHolena2020}, nonparametric tree estimation \cite{SegersUyttendaele2014}, heterogeneous families \cite{GoreckiHofertHolena2017}, outer-power transformations \cite{GoreckiHofertOkhrin2021}, penalization \cite{OkhrinRistig2024} and inference for overparametrized HACs \cite{PerreaultTangPanReid2025}. Nevertheless, the unknown tree can be sensitive to sampling variation and difficult to estimate in high dimensions.

We propose a random-subspace HAC (RHAC) ensemble inspired by random-subspace methods and bagging \cite{Ho1998,Breiman1996,Breiman2001}. Instead of estimating one $d$-dimensional HAC, we fit HACs on random subsets of variables, embed them into the full dimension by adding independent margins, and average the resulting copulas. Observations may additionally be bootstrapped. The contributions are a valid high-dimensional copula mixture, a characterization of its structural shrinkage, and diagnostics of local structural stability. Simulations and an empirical application illustrate the benefits and limitations of RHAC as a regularized complement to full HAC estimation.

\section{Copulas and hierarchical Archimedean copulas}
\label{sec:hac}

Let $X=(X_1,\ldots,X_d)^\top$ have joint distribution $F$ and continuous margins $F_1,\ldots,F_d$. By Sklar's theorem, $F(x)=C\{F_1(x_1),\ldots,F_d(x_d)\}$ for a unique copula $C$. Given observations $X_i=(X_{i1},\ldots,X_{id})^\top$, define the pseudo-observations
\[
    \widehat U_{ij}=\frac{1}{n+1}\sum_{k=1}^n {\bf 1}\{X_{kj}\leq X_{ij}\} = \frac{R_{ij}}{n+1},\qquad i=1,\ldots,n,\quad j=1,\ldots,d,
\]
where $R_{ij}$ is the rank of $X_{ij}$ within margin $j$ (assuming no ties). The indicator concerns only margin $j$; joint indicators are used instead in the empirical copula.

A $d$-dimensional Archimedean copula has the form
\[
    C(u_1,\ldots,u_d)=\psi\{\psi^{-1}(u_1)+\cdots+\psi^{-1}(u_d)\},
\]
where $\psi:[0,\infty)\to[0,1]$ is a decreasing generator satisfying the usual regularity conditions. Common examples include Clayton, Gumbel, and Frank copulas. Many one-parameter families have a one-to-one relation between the parameter $\theta$ and Kendall's tau, which makes the tau scale useful for interpretation and aggregation.

A HAC nests Archimedean copulas along a rooted tree, with variables as leaves and copulas as internal nodes. For example, let $C_\theta$ denote a Clayton copula with parameter $\theta>0$ and Kendall's tau $\theta/(\theta+2)$. The four-dimensional HAC
\begin{equation}
    C(u_1,u_2,u_3,u_4)=C_{0.5}\{C_2(u_1,u_2),C_1(u_3,u_4)\}\label{eq:example}
\end{equation}
has within-pair Kendall's taus $1/2$ and $1/3$, respectively, and cross-pair Kendall's tau $1/5$. The parent parameter does not exceed either child parameter, satisfying the Clayton nesting condition. Unlike an ordinary Archimedean copula, this HAC distinguishes within-group and between-group dependence.

Let $\mathcal T$ be a rooted tree with leaf set $\{1,\ldots,d\}$. Write $u_v$ for the subvector indexed by the descendant leaves of node $v$. At a leaf $w=j$, define $C_w(u_w)=u_j$. For an internal node $v$ with generator $\psi_v$ and children $\mathrm{ch}(v)$, set
\[
    C_v(u_v)=\psi_v\left(\sum_{w\in\mathrm{ch}(v)}\psi_v^{-1}\{C_w(u_w)\}\right).
\]
The full HAC is the copula at the root. Validity requires appropriate nesting conditions on the generators and parameters, which must be checked family by family.

\section{Random-subspace HAC ensembles}
\label{sec:method}
Let $\widehat U_i=(\widehat U_{i1},\ldots,\widehat U_{id})^\top$ be the pseudo-observation vector of observation $i$ defined in Sect.~\ref{sec:hac}. Fix $2\leq m<d$ and, for $b=1,\ldots,B$, proceed as follows:
\begin{enumerate}
    \item Draw a subset $S_b\subset\{1,\ldots,d\}$ with $|S_b|=m$.
    \item Optionally draw $I_b=(i_{b1},\ldots,i_{bn_b})$ with replacement from $\{1,\ldots,n\}$ (default $n_b=n$); otherwise set $I_b=(1,\ldots,n)$.
    \item Estimate a HAC $\widehat C_b$ on $\{\widehat U_{i,S_b}:i\in I_b\}$, using methods from \cite{OkhrinOkhrinSchmid2013a} or \cite{OkhrinRistig2024}.
    \item Embed it into $[0,1]^d$ by
    \[
        \widetilde C_b(u)=\widehat C_b(u_{S_b})\prod_{j\notin S_b}u_j .
    \]
\end{enumerate}
The RHAC estimator is the weighted mixture
\[
    \widehat C_{\mathrm{RHAC}}(u)=\sum_{b=1}^B w_b\widetilde C_b(u),
    \qquad w_b\geq 0,
    \quad \sum_{b=1}^B w_b=1.
\]

If some base estimations fail, $B$ subsequently denotes the number of retained components, and the mixture weights are renormalized accordingly. Uniform weights $w_b=1/B$ define the basic ensemble. Other weights may use goodness-of-fit or out-of-bag scores. The result is a copula mixture, not generally a single HAC.

Considering our example \eqref{eq:example} with $d=4$, take $m=2$, $B=2$, $S_1=\{1,2\}$ and $S_2=\{3,4\}$, with equal weights and fitted Clayton copulas $C_2$ and $C_1$ (subscripts here denote parameters). Then
\[
 \widehat C_{\mathrm{RHAC}}(u)=\tfrac12 C_2(u_1,u_2)u_3u_4+\tfrac12 C_1(u_3,u_4)u_1u_2.
\]
Its $(1,2)$ margin is $\tfrac12 C_2(u_1,u_2)+\tfrac12 u_1u_2$ with the true one being $C_2(u_1,u_2)$, whereas its $(1,3)$ margin is $u_1u_3$, while its true margin is given by $C_{0.5}(u_1,u_3)$. Thus the embedding attenuates dependence within selected pairs and cannot represent dependence between pairs that never occur together.

\subsection{Choice of the subspace dimension}
\label{sec:subspace-dimension}
The subspace dimension $m$ controls the trade-off between estimation variability, approximation bias and computational cost. Under uniform subsampling, the probability of including a given pair $(i,j)$ is
\[
 p_{ij}=\Pr(i,j\in S_b)=\frac{m(m-1)}{d(d-1)}.
\]
More generally, a fixed $k$-subset is included with probability $\binom{m}{k}/\binom{d}{k}$ for $k\leq m$ (zero otherwise). With $m\approx d/3$, pair coverage approaches $1/9$ as $d$ increases; with $m\approx\sqrt d$, it tends to zero at rate $1/d$. Components not containing both variables contribute independence for that pair.

For practical tuning, start with $m=\max\{2,\lceil d/3\rceil\}$ for $d\geq3$, and compare smaller and larger admissible sizes if possible. Prefer larger subspaces for strong or extensive dependence and smaller ones for weak, sparse dependence. A held-out projection-based goodness-of-fit criterion can guide the choice. Monitor $B\widehat p_{ij}$ for pairs of interest and increase $B$ if joint-selection counts are insufficient. Increasing $B$ reduces Monte Carlo variability, not the structural shrinkage induced by small $m$. The suggested starting value is a heuristic, not a universally optimal choice.

The total fitting cost is approximately $BT(m,n)$, where $T(m,n)$ is the cost of a single base fit, although the base estimations can be parallelized.

\subsection{Variable sampling schemes}
\label{sec:sampling}
Uniform sampling gives equal coverage but may rarely select strongly dependent variables together. A dependence-weighted alternative assigns larger sampling weights to variables exhibiting stronger overall dependence. Let \(\widehat\tau_{j\ell}\) denote the empirical Kendall's tau between variables \(j\) and \(\ell\). Define
\[
a_j=\varepsilon+\sum_{\ell\neq j}|\widehat\tau_{j\ell}|,\qquad p_j=\frac{a_j}{\sum_{r=1}^d a_r},
\]
where \(\varepsilon=10^{-8}\) ensures strictly positive sampling weights. Each subset \(S_b\) of size \(m\) is drawn without replacement using these weights. The scores are computed once from the full sample and remain fixed throughout the ensemble construction. Unlike uniform sampling, this scheme favours variables with stronger overall connectivity, although it does not explicitly target individual pairs or clusters.

Variable subsampling perturbs the set of available variables, whereas observation bootstrap additionally perturbs the sample used to fit each local HAC. Bootstrap is optional because the estimator is already randomized by variable selection. We recommend omitting it for estimation unless validation shows an improvement, and using it when stability under observation resampling is of interest. Here resampling the pseudo-observations assesses variability conditional on the original marginal transformations.


\section{Structure and parameter aggregation}
\label{sec:aggregation}
Besides estimating the copula, RHAC produces diagnostics that are often more interpretable than a single fitted tree. Let $\mathcal T_b$ denote the HAC tree fitted in ensemble member $b$. The selection frequency of a pair is
\[
    \widehat p_{ij}=\frac{1}{B}\sum_{b=1}^B {\bf 1}\{i,j\in S_b\}.
\]
Under uniform subsampling and negligible estimation failures, this quantity should be close to $m(m-1)/\{d(d-1)\}$ and mainly checks whether the sampling scheme covers the variables as intended. Under dependence-weighted sampling, it becomes a diagnostic of how often the algorithm actively explores a pair.

More informative is the conditional co-clustering frequency
\[
    \widehat q_{ij}=\frac{\sum_{b=1}^B {\bf 1}\{i,j\in S_b\}{\bf 1}\{i,j\text{ are joined early in }\mathcal T_b\}}{\sum_{b=1}^B {\bf 1}\{i,j\in S_b\}} .
\]
The phrase ``joined early'' can mean, for example, that $i$ and $j$ form a two-leaf subtree or that their lowest common ancestor is below a prescribed depth. Large values of $\widehat q_{ij}$ indicate that the variables are repeatedly grouped once they are jointly selected. Low values despite high pairwise Kendall's tau indicate that the variables rarely form a direct local subtree, although they may belong to a larger common cluster.

For larger sets $A\subset\{1,\ldots,d\}$, one can similarly define a subtree frequency
\[
    \widehat q_A=\frac{\sum_{b=1}^B {\bf 1}\{A\subset S_b\}{\bf 1}\{A\text{ forms a subtree in }\mathcal T_b\}}{\sum_{b=1}^B {\bf 1}\{A\subset S_b\}} .
\]
Both conditional frequencies are undefined when their denominator is zero. For example, if a pair is selected 40 times in $B=100$ fits and forms a two-leaf subtree in 30 of those fits, its selection and co-clustering frequencies are $0.4$ and $0.75$, respectively. Reporting both distinguishes coverage from conditional structural stability.

If a node $v$ appears repeatedly in the ensemble, its parameters can be averaged on the Kendall's tau scale. If $\widehat\theta_{v,r}$ is the parameter in occurrence $r=1,\ldots,N_v$, set $\widehat\tau_{v,r}=\tau(\widehat\theta_{v,r})$ and
\[
    \overline\tau_v=\frac{1}{N_v}\sum_{r=1}^{N_v}\widehat\tau_{v,r},
    \qquad
    \overline\theta_v=\tau^{-1}(\overline\tau_v).
\]
The inverse transformation is meaningful for a common family with a one-to-one tau--parameter map. Similarly, averaging the implied pairwise taus over components containing the pair provides a conditional local-dependence summary, not in general Kendall's tau of the final mixture.

\section{Basic properties and projection diagnostics}
\label{sec:properties}

\begin{proposition}
\label{prop:validity} If each $\widehat C_b$ is a valid copula on its selected subset and the mixture weights are nonnegative and sum to one, then $\widehat C_{\mathrm{RHAC}}$ is a $d$-dimensional copula.
\end{proposition}

\begin{proof} Independently augment a vector with copula $\widehat C_b$ by standard uniform variables in the omitted coordinates. Its joint distribution function is $\widetilde C_b$ and all margins are uniform. The weighted average of these distribution functions is again a distribution function with uniform margins, hence a copula. 
\end{proof}

For a subset $A\subset\{1,\ldots,d\}$, the marginal copula of RHAC is obtained by setting $u_j=1$ for $j\notin A$:
\[
    \widehat C_{\mathrm{RHAC},A}(u_A)=\sum_{b=1}^B w_b\widehat C_{b,A\cap S_b}(u_{A\cap S_b})\prod_{j\in A\setminus S_b}u_j .
\]
Here the copula of an empty intersection is interpreted as 1. Components containing at most one variable of $A$ contribute independence. Low-dimensional projections are useful because full-dimensional copula values are often close to zero in large $d$. In particular, writing $\pi_{ij}=\sum_{b:\,i,j\in S_b}w_b$, the bivariate margin equals
\[
    \widehat C_{ij}(u,v)=\sum_{b:\,i,j\in S_b}w_b\widehat C_{b,ij}(u,v)+(1-\pi_{ij})uv.
\]

Since the Fr\'echet--Hoeffding bounds imply $\|C-\Pi\|_\infty\leq 1/4$ for any bivariate copula $C$, where $\Pi(u,v)=uv$, we obtain $\|\widehat C_{ij}-\Pi\|_\infty\leq \sum_{b:\,i,j\in S_b} w_b\|\widehat C_{b,ij}-\Pi\|_\infty \leq \frac{\pi_{ij}}{4}$. For equal mixture weights, $\pi_{ij}=\widehat p_{ij}$, irrespective of the variable sampling scheme. This bound characterizes shrinkage of the copula function rather than Kendall's tau, which is not linear under mixing.

\begin{proposition}
\label{prop:coverage}
Suppose that $|S_b|=m$ for all ensemble members and that the mixture weights are nonnegative and sum to one. Then, irrespective of the variable sampling scheme,
\[
    \frac{1}{\binom{d}{2}} \sum_{i<j}\pi_{ij} = \frac{m(m-1)}{d(d-1)}.
\]
Consequently,
\[
    \frac{1}{\binom{d}{2}}\sum_{i<j} \|\widehat C_{ij}-\Pi\|_\infty\leq\frac{m(m-1)}{4d(d-1)},
\]
where $\Pi(u,v)=uv$.
\end{proposition}

\begin{proof}
Each subset $S_b$ contains exactly $\binom{m}{2}$ pairs.
Hence,
\[
    \sum_{i<j}\pi_{ij}=\sum_{b=1}^{B}w_b\sum_{i<j}\mathbf{1}\{i,j\in S_b\}=\binom{m}{2}.
\]
The second assertion follows from the preceding
pairwise bound.
\end{proof}
Thus, dependence-weighted sampling redistributes pairwise coverage rather than increasing it overall. This property suggests that RHAC may be particularly useful for sparse dependence structures, whereas strong and widespread dependence may require larger subspaces.

Even if the selected bivariate margins were estimated perfectly, the resulting approximation would satisfy
\[
    \widehat C_{ij}-C_{ij} = (1-\pi_{ij})(\Pi-C_{ij}).
\]
Thus, for dependent pairs, increasing $B$ alone cannot eliminate the approximation bias induced by the independence embedding if the joint-selection weight remains bounded away from one.

\section{Simulation study}
\label{sec:simulation}
The simulation compares RHAC with a full HAC estimator across sample sizes $n\in\{250,500,1000\}$ and dimensions $d\in\{10,25,50,75,100,200\}$, with $M=50$ replications per design point. Observations are generated on the copula scale. The goal is not to show uniform dominance, but to identify settings in which a random-subspace mixture is statistically more stable or remains practically feasible compared with one full high-dimensional HAC.

\subsection{Data-generating processes}
\label{sec:dgp}
The data-generating processes are chosen to cover both correctly structured and misspecified settings:
\begin{enumerate}
    \item \textit{Block dependence}: Variables are partitioned into mutually independent blocks of five consecutive variables. Within each block, dependence follows a fully nested Clayton HAC with internal node parameters corresponding to Kendall's tau values of 0.30, 0.45, 0.60 and 0.75.
    \item \textit{Independence}: all variables are independent. This is a benchmark for overfitting and spurious dependence.
    \item \textit{Gaussian AR(1) copula}: the latent correlation matrix has entries $R_{ij}=0.5^{|i-j|}$.
    \item \textit{Gaussian sparse precision copula}: edges are sampled independently with probability $\min\{1,3/(d-1)\}$. Nonzero off-diagonal precision entries have random signs and absolute values drawn uniformly from $[0.10,0.35]$. Diagonal entries equal the absolute off-diagonal row sums plus $0.20$. The correlation matrix is obtained by standardizing the inverse precision matrix.
    \item \textit{$t$ AR(1) copula}: the heavy-tailed analogue of the Gaussian AR(1) design with four degrees of freedom.
    \item \textit{$t$ sparse precision copula}: the same random precision construction with four degrees of freedom.
    \item \textit{Gaussian block copula}: variables are partitioned into blocks of five, with within-block correlation $0.6$ and between-block correlation $0.1$.
    \item \textit{Clayton chain}: a first-order Markov construction with Clayton conditional copulas and parameters equidistantly spaced between $1.4$ and $2.6$.
\end{enumerate}
The Gaussian and $t$ designs deliberately introduce model misspecification, since both competing estimators are fitted as Clayton HACs. This allows us to evaluate whether RHAC gives a useful approximation even when the true copula is not itself an HAC.

\subsection{Estimators and tuning}
\label{sec:estimators}
The full HAC estimator is fitted to all $d$ variables. RHAC uses $B=500$ attempted base fits and subspace size $m=\lceil d/3\rceil$. Observation bootstrap is omitted to isolate the effect of variable subsampling. Variable subsets are sampled either uniformly or without replacement using the variable-specific sampling weights defined in Sect.~\ref{sec:method}. All successfully estimated base HACs receive equal mixture weights, while failed fits are discarded. Both the full and base HACs are estimated using the \texttt{estimate.copula} function of the \texttt{HAC} R package \cite{OkhrinRistig2014}, with \texttt{method=1} and \texttt{epsilon=0}. Estimation time is measured as elapsed wall-clock time, excluding the computation of evaluation criteria. Simulation replications are parallelized, while the base fits within each RHAC ensemble are performed sequentially.

All fitted HACs use the Clayton family to isolate the effect of aggregation. The choice $m=\lceil d/3\rceil$ follows the coverage argument in Sect.~\ref{sec:method}; it reduces the dimension of the base estimation problem while avoiding the asymptotically vanishing pairwise inclusion probability associated with the $\sqrt d$ rule under uniform sampling. This choice is not claimed to be optimal. Clayton is a computationally favourable benchmark for the full estimator; smaller base dimensions may be particularly useful for families with more demanding density evaluations.

\subsection{Evaluation criteria}
\label{sec:evaluation}
Let $\widehat C_A$ and $C_A$ denote the fitted and true marginal copulas on the variables indexed by $A$, obtained by setting coordinates outside $A$ to one. For each $k\in\{2,3,4\}$, we independently draw $N_{\mathrm{proj}}=50$ random subsets $A_1,\ldots,A_{N_{\mathrm{proj}}}$ of size $k$. For each subset, $N_{\mathrm{eval}}=500$ evaluation points $u_{A_r}^{(\ell)}$ are independently drawn from the uniform distribution on $[0,1]^k$. We define
\[
    \operatorname{ISE}_k=\frac{1}{N_{\mathrm{proj}}}\sum_{r=1}^{N_{\mathrm{proj}}}\frac{1}{N_{\mathrm{eval}}}\sum_{\ell=1}^{N_{\mathrm{eval}}}\left\{\widehat C_{A_r}(u_{A_r}^{(\ell)})-C_{A_r}(u_{A_r}^{(\ell)})\right\}^2 .
\]
This criterion provides a Monte Carlo approximation to the average integrated squared error $\int_{[0,1]^k}(\widehat C_A-C_A)^2\,du_A$ over all subsets of size $k$. It measures the discrepancy between entire marginal copula functions rather than individual dependence coefficients. The cases $k=3,4$ assess the reproduction of higher-dimensional marginal dependence beyond pairs. Subsets and evaluation points are drawn separately for the two estimators. For the Clayton chain DGP, the true copula is approximated using an independent Monte Carlo sample of 50,000 observations.

We also assess the recovery of pairwise dependence using
\[
    \operatorname{MSE}_{\tau}
    =
    \frac{2}{d(d-1)}
    \sum_{1\leq i<j\leq d}
    (\widehat\tau^{\mathrm{model}}_{ij}
    -\tau^{\mathrm{ref}}_{ij})^2,
\]
where $\widehat\tau^{\mathrm{model}}_{ij}$ denotes the model-implied Kendall's tau, approximated empirically from 1,500 observations simulated from the fitted copula. For RHAC, the observations are generated from the entire mixture, rather than averaging component-specific Kendall's taus, since Kendall's tau is nonlinear in the copula.

The reference values $\tau^{\mathrm{ref}}_{ij}$ are approximated using an independent sample of 5,000 observations from the data-generating copula. For the random Gaussian and $t$ sparse-precision scenarios, they are obtained analytically as $\tau^{\mathrm{ref}}_{ij}=2\arcsin(\rho_{ij})/\pi$, where $\rho_{ij}$ is the corresponding entry of the replication-specific correlation matrix. For these scenarios, Kendall's tau MSE is reported only for $n=250$ and dependence-weighted sampling. We also record the total estimation time, including all 500 attempted base fits for RHAC. Results are summarized by relative ratios
\[
    R_E=
    \frac{\operatorname{mean}(E_{\mathrm{RHAC}})}
         {\operatorname{mean}(E_{\mathrm{Full\ HAC}})}.
\]

\begin{figure}[t]
    \centering
    \includegraphics[width=0.9\textwidth]{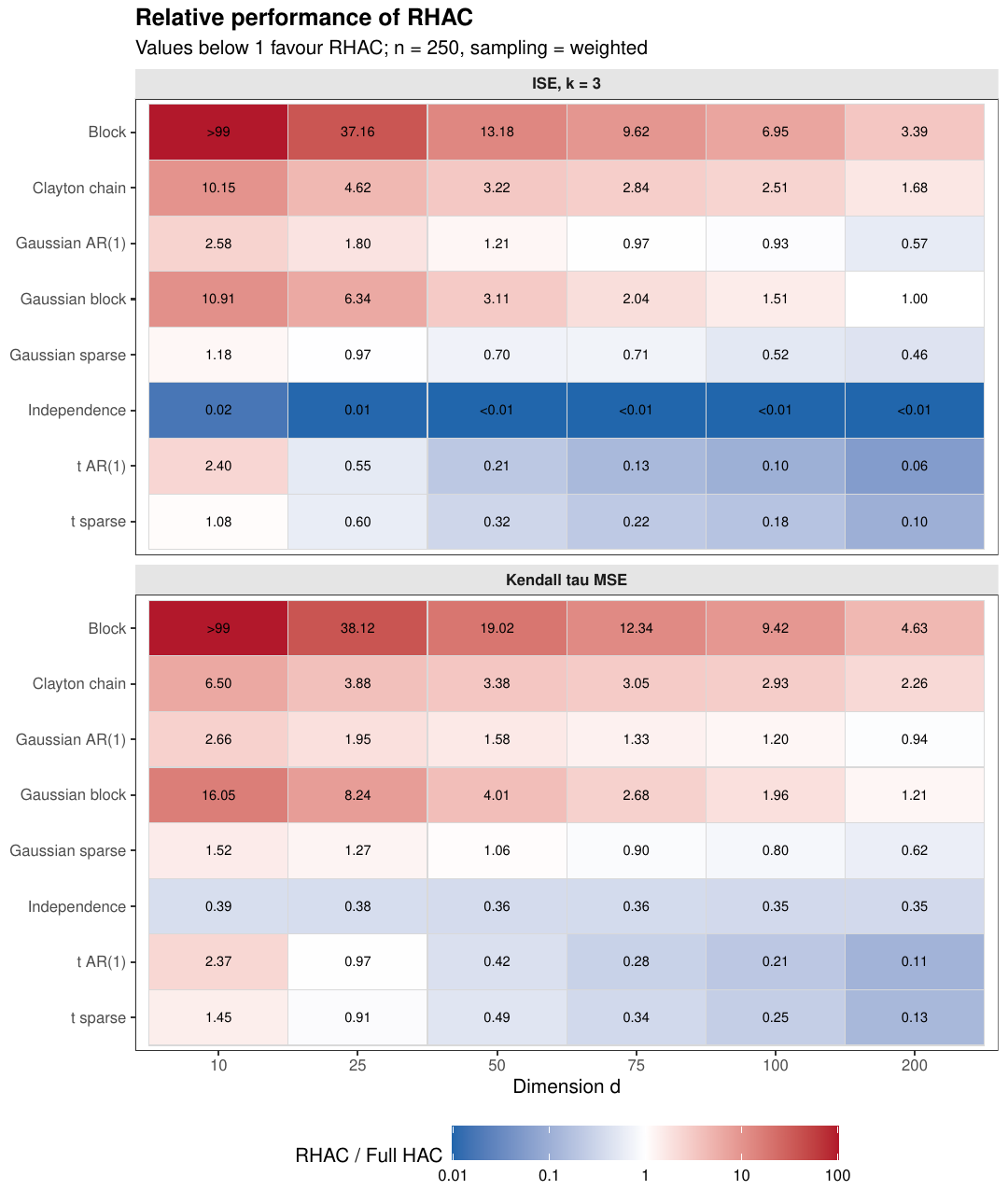}
    \caption{Relative performance of RHAC compared with full HAC for $n=250$ and dependence-weighted sampling. Each cell reports the ratio of the mean errors of RHAC and full HAC. Values below one favour RHAC.}
    \label{fig:simulation-main}
\end{figure}

Figure~\ref{fig:simulation-main} summarizes the results for $n=250$ and dependence-weighted sampling. RHAC is not uniformly more accurate than full HAC. It performs particularly well under independence, where structural shrinkage reduces spurious dependence, but loses accuracy for strong block and Clayton-chain structures. For the Gaussian sparse-precision design, RHAC achieves a smaller Kendall's tau MSE from $d=75$ onwards, whereas for its $t$ counterpart this occurs already at $d=25$. At $d=200$, the corresponding MSE reductions are approximately $38\%$ and $87\%$. These findings illustrate the dimension-dependent trade-off between regularization and approximation bias discussed in Sect.~\ref{sec:properties}. The total estimation time of RHAC is substantially larger in the considered Clayton setting, with runtime ratios ranging approximately from 57 to 84 for the displayed simulation configurations. Parallel computation and numerical feasibility for more demanding copula families are potential advantages rather than demonstrated speed gains.

\section{Empirical illustration}
\label{sec:empirical}
We consider the body dimensions dataset of \cite{HeinzEtAl2003}, available in the R package \texttt{openintro}. It comprises $n=507$ individuals with $d=21$ skeletal diameter and body girth measurements. Men and women are pooled for this descriptive analysis. The data are randomly split into 405 training and 102 test observations. Marginal transformations are estimated from the training sample, accounting for ties through midranks.
We compare full Clayton HAC estimation, independence and RHAC with $m\in\{7,14\}$, $B=500$, dependence-weighted sampling and no observation bootstrap. All fits are successful. Accuracy is assessed by squared discrepancies between fitted marginal copulas and joint empirical CDFs of the transformed test subvectors, using 30 random projections and 200 uniform evaluation points per projection for $k\in\{2,3\}$, common to all estimators.

Relative to full HAC, the errors for $k=2,3$ are $(4.37,5.30)$ for RHAC with $m=7$, $(2.41,2.63)$ for $m=14$, and $(5.10,6.29)$ for independence. All training-sample pairwise Kendall's taus are positive, with an average of $0.45$. By Proposition~\ref{prop:coverage}, average pair coverage increases from $0.10$ to $0.433$ as $m$ increases from 7 to 14. The corresponding reduction in estimation error is consistent with the structural shrinkage discussed in Sect.~\ref{sec:properties}.
\begin{figure}[t]
    \centering
    \includegraphics[width=\textwidth]{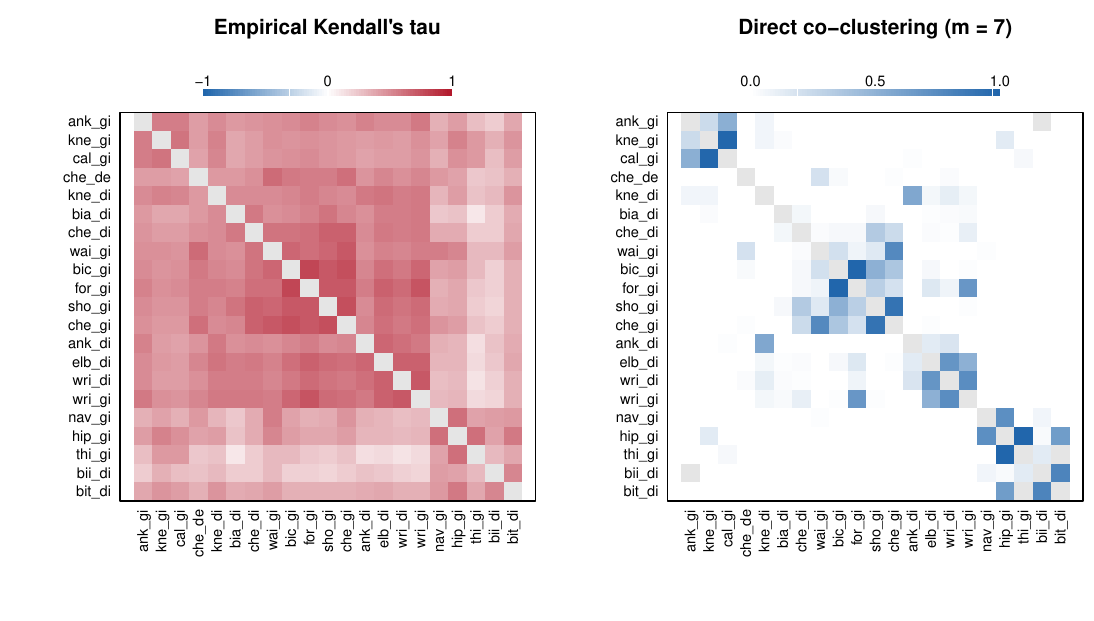}
    \caption{Training-sample Kendall's tau (left) and conditional direct co-clustering frequencies for RHAC with $m=7$ (right). Direct co-clustering corresponds to two-leaf subtrees. Grey cells indicate diagonal entries or fewer than 20 joint selections. Variable suffixes gi, di and de denote girth, diameter and depth, respectively.}
    \label{fig:empirical-structure}
\end{figure}
Figure~\ref{fig:empirical-structure} illustrates the additional structural information provided by RHAC. Hip and thigh girth and elbow diameter and biceps girth have almost identical empirical Kendall's taus ($0.621$), but form two-leaf subtrees in 36 out of 36 and 3 out of 64 jointly selected components, respectively, for $m=7$. Thus, conditional co-clustering frequencies distinguish local hierarchical structures beyond pairwise concordance, even when full HAC achieves better estimation accuracy.

\section{Discussion and conclusion}
\label{sec:conclusion}
RHAC provides a valid copula mixture and interpretable diagnostics of local hierarchical stability. The independence embedding regularizes dependence but imposes structural shrinkage governed by the relative subspace dimension. Simulations demonstrate potential accuracy gains in sparse and weak dependence settings, at increased total computational cost. The empirical application shows that co-clustering frequencies reveal local hierarchical structures beyond pairwise concordance, even when full HAC achieves better estimation accuracy. An open question is how to select subspaces such that strongly dependent variables are jointly sampled sufficiently often without increasing the subspace dimension. RHAC thus complements rather than replaces full HAC estimation.

\end{document}